\documentclass[11pt,a4paper]{article}
\usepackage[margin=23mm]{geometry}
\usepackage{amsmath,amssymb,graphicx,upgreek}
\usepackage[numbers,sort&compress]{natbib}
\usepackage[font=small,labelfont=bf,labelsep=period]{caption}
\usepackage{xcolor}
\definecolor{citationblue}{HTML}{245587}
\usepackage[bookmarksopen,bookmarksopenlevel=1]{hyperref}
\hypersetup{colorlinks=true,allcolors=black,citecolor=citationblue}
\usepackage{bookmark}
\date{}

\graphicspath{{./}{figs/}}

\title{Flow of supercooled liquids modulates glass yielding}

\author{Dong-Xu Yu\textsuperscript{\(\dagger\)}, Ke-Qi Zeng\textsuperscript{\(\dagger\)}, Zhe Wang\textsuperscript{\hyperlink{corresponding-author-note}{*}}\\[0.75em]
  \parbox{0.90\textwidth}{\centering\small
    Department of Engineering Physics and Key Laboratory of Particle and Radiation Imaging
    (Tsinghua University) of Ministry of Education, Tsinghua University, Beijing 100084, China.}}

\begin{document}

\pdfbookmark[1]{Title and abstract}{frontmatter}
\maketitle
\vspace{6.2mm}

\begin{abstract}

For millennia, glass has been fabricated by shaping flowing supercooled melt, followed by quenching to arrest the structure. 
Nevertheless, most studies of glass yielding focus on quenching effects, while leaving prior flow unexplored. 
Herein, we adopt computer simulations complemented by theoretical analysis to uncover how flow of supercooled liquids tunes glass yielding. 
We find that at appropriate processing temperatures, glass yielding undergoes a ductile-to-brittle transition as the flow rate of the pre-quench supercooled liquid increases, 
and the transition threshold well matches the onset flow rate of pronounced shear thinning. 
This correlation arises from rate-dependent dynamic heterogeneity in the pre-quench flow. 
Slow regions in flow are annealed to deeper potential-energy basins once the flow enters the shear-thinning regime. 
Quenching preserves these annealed local regions in the glass, which yield abruptly and trigger global brittle failure. 
These results reveal pre-quench flow as an overlooked but crucial variable in glass formation, one that can be used to tailor the yielding behavior of glasses.

\end{abstract}

\begingroup
\renewcommand{\thefootnote}{\fnsymbol{footnote}}
\footnotetext[2]{Dong-Xu Yu and Ke-Qi Zeng contributed equally to this work.}
\footnotetext[1]{\hypertarget{corresponding-author-note}{Corresponding author:} Zhe Wang
  (\href{mailto:zwang2017@mail.tsinghua.edu.cn}{\textcolor{citationblue}{zwang2017@mail.tsinghua.edu.cn}}).}
\endgroup
\vfill
\clearpage

\pdfbookmark[1]{Introduction}{intro}

Glass has been made for more than four thousand years, with each era developing new forming methods \cite{Rasmussen2026book}. 
By about 1500 BC, Mesopotamian and Egyptian glassmakers fabricated small vessels around removable cores. 
Glassblowing, invented around the first century BC, turned glass into an everyday material in the Roman world. 
The twentieth century brought a great variety of new processing routes and products, including float glasses, drawn optical fibers, and molded metallic glasses. 
Diverse as these techniques are, they share two core steps \cite{cummings2002book}: 
a supercooled melt is first forced to flow, and once the sample attains its target shape, it is rapidly quenched into a glass.

Rational control of flow is critical for the fabrication of glass. 
For example, flow rate strongly affects the shaping, such as the thickness of a glass sheet \cite{floatglass2012} and the completeness of mold filling \cite{li2013acta,zhang2017review}. 
Furthermore, flow leaves a lasting signature after shaping: glasses retain residual stresses imprinted by the pre-quench flow \cite{ballauff2013prl}, 
which in turn govern the mechanical properties of final products \cite{patinet2020prl,cloitre2025prx,martens2022softmatter,owens2025prl,sun2016acta,fiber2025silicon}. 
Despite the significance of flow, most existing literature focuses on the glasses formed by quenching supercooled liquids at rest \cite{berthier2011rmp,langer2014ropp}, 
with great attention to how these glasses yield \cite{bonn2017rmp,ductiletobrittle2024softmatter,berthier2025nrphys}. 
Numerous studies \cite{ductiletobrittle2024softmatter,berthier2025nrphys} show that, depending on thermal history, 
such glasses can exhibit either ductile or brittle yielding, and the physical origin of this difference remains actively debated.

Given that flow is indispensable during the fabrication of most glass products, and the yielding behavior decisively determines glass performance, 
clarifying how the flow of supercooled liquids modulates glass yielding is of both scientific and practical importance. 
Herein, we address this question using computer simulations complemented by theoretical analysis. 
We find that, within an appropriate range of processing temperature, glass yielding exhibits a transition from ductile to brittle as the pre-quench flow rate increases. 
The threshold of this transition exactly coincides with the onset flow rate for pronounced shear thinning of the supercooled liquid. 
The microscopic origin of this correlation lies in the rate-dependent dynamic heterogeneity in flowing supercooled liquid. 
Due to the heterogeneous distribution of intrinsic local mobility \cite{berthier2011rmp,yamamoto1998pre}, different regions in flow exhibit either solid-like or liquid-like response to external shear, 
which underlies the macroscopic nonlinear viscoelasticity. 
Once the flow enters the shear-thinning regime, solid-like regions are ``annealed'', in the sense that their configurations are driven toward deeper potential-energy basins. 
After flow cessation and rapid cooling, the heterogeneous features of flow are inherited by the resulting glass. 
In particular, when the pre-quench flow falls within the shear-thinning regime, the annealed local regions exhibit brittle yielding, resulting in global brittleness of the glass.

\section{Results}

\subsection{Pre-quench flow modulates yielding behavior}

We simulate the Kob-Andersen (KA) system (Methods) \cite{KA1995pre} to explore the effect of pre-quench flow on glass yielding. 
A metallic system is also simulated, and its results are presented in the Supplementary Information (SI). 
Figure~\ref{fig:1}(a) shows the steady-shear viscosity \(\eta\) as a function of shear rate \(\dot{\gamma}\) for the KA system at temperature \(T = 0.45\), 0.48, and 0.52. 
These temperatures lie within the supercooled regime but are higher than the mode-coupling temperature \(T_{\mathrm{MCT}} = 0.435\) \cite{KA1995pre}, 
corresponding to the typical temperature window for glass forming \cite{Rasmussen2026book}. 
For all shown temperatures, \(\eta\left( \dot{\gamma} \right)\) is Newtonian at low \(\dot{\gamma}\), 
and progressively exhibits a power-law thinning as \(\eta\left( \dot{\gamma} \right)\sim{\dot{\gamma}}^{- \lambda}\) as \(\dot{\gamma}\) increases \cite{miyazaki2024communphys}. 
We denote the \(\dot{\gamma}\) at which \(\eta\left( \dot{\gamma} \right)\) enters the power-law-thinning regime as \({\dot{\gamma}}_{\mathrm{pl}}\), and mark them in Fig.~\ref{fig:1}(a).

\bookmark[level=3,dest=\getrefbykeydefault{fig:1}{anchor}{Doc-Start}]{Figure 1}
\begin{figure}[p]
  \centering
  \includegraphics[width=\linewidth,height=.66\textheight,keepaspectratio]{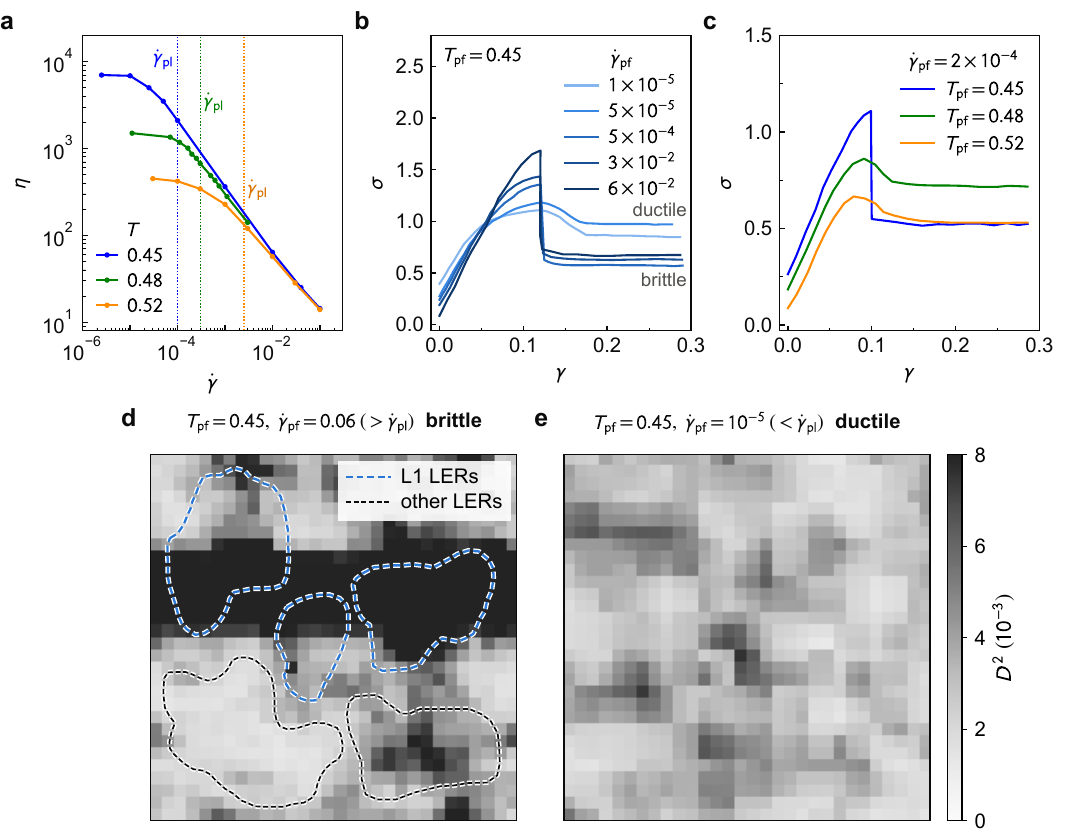}
  \caption{\textbf{Pre-quench flow modulates glass yielding.} 
           \textbf{a} Shear viscosity \(\eta\) of the KA liquid as a function of shear rate \(\dot{\gamma}\) for three temperatures. 
                      Vertical dotted lines denote the rates \({\dot{\gamma}}_{\mathrm{pl}}\) at which the flow enters the power-law shear-thinning regime. 
           \textbf{b} AQS responses \(\sigma(\gamma)\) of the resulting glasses formed under the pre-quench conditions of \(T_{\mathrm{pf}} = 0.45\) and several shear rates. 
           \textbf{c} AQS responses \(\sigma(\gamma)\) of the resulting glasses formed under the pre-quench conditions of \({\dot{\gamma}}_{\mathrm{pf}} = 2 \times 10^{- 4}\) and several temperatures. 
           \textbf{d} Distribution of particle nonaffine displacement \(D^{2}\) accumulated from the beginning of AQS to the emergence of steady flow in resulting glass formed 
                      under \(T_{\mathrm{pf}} = 0.45\) and \({\dot{\gamma}}_{\mathrm{pf}} = 0.06\) (\(> {\dot{\gamma}}_{\mathrm{pl}}\)). 
           \textbf{e} \(D^{2}\) under \(T_{\mathrm{pf}} = 0.45\) and \({\dot{\gamma}}_{\mathrm{pf}} = 10^{- 5}\) (\(< {\dot{\gamma}}_{\mathrm{pl}}\)).}
  \label{fig:1}
\end{figure}

To capture the core feature of the ``flow---arrest'' process in glass fabrication in simulation, 
we carry out a protocol by first shearing the supercooled system at \(T = T_{\mathrm{pf}}\) into a steady state with a given rate \({\dot{\gamma}}_{\mathrm{pf}}\), 
then halting the flow and simultaneously quenching the system to \(T = 0\). 
Here, the subscript ``pf'' denotes the pre-quench flow conditions. 
After a while of relaxation after quench, the system becomes a zero-temperature glass with residual stress that stays stationary over our observation window. 
Here, a cooling rate of 10\textsuperscript{-5}, corresponding to about 10\textsuperscript{12} K/s in realistic condition, is adopted.
With such a fast rate, the relaxation during quench is strongly suppressed and, consequently, the resulting glass retains the signature of the pre-quench flow state to the greatest extent. 
We deform the resulting glasses by athermal quasistatic shear (AQS, see Methods) along the pre-quench flow direction \cite{maloney2006pre}, 
and show the stress (\(\sigma\))---strain (\(\gamma\)) curves with different \({\dot{\gamma}}_{\mathrm{pf}}\) at \(T_{\mathrm{pf}} = 0.45\) in Fig.~\ref{fig:1}(b). 
For \({\dot{\gamma}}_{\mathrm{pf}}\) smaller than \({\dot{\gamma}}_{\mathrm{pl}}\), the response exhibits a ductile yielding behavior. 
This is consistent with the results of poorly annealed glasses obtained by rapidly quenching a quiescent glass former \cite{ozawa2018pnas,karmakar2025prl}. 
For \({\dot{\gamma}}_{\mathrm{pf}} > {\dot{\gamma}}_{\mathrm{pl}}\), on the contrary, a brittle behavior is seen. 
The ductile-to-brittle transition as \({\dot{\gamma}}_{\mathrm{pf}}\) crosses \({\dot{\gamma}}_{\mathrm{pl}}\) from below has also been observed at \(T_{\mathrm{pf}} = 0.48\) and 0.52. 
To further highlight the critical role of \({\dot{\gamma}}_{\mathrm{pl}}\), 
we plot \(\sigma(\gamma)\) of the glasses obtained with \({\dot{\gamma}}_{\mathrm{pf}} = 2 \times 10^{- 4}\) for the above three \(T_{\mathrm{pf}}\) in Fig.~\ref{fig:1}(c). 
It is seen that at \(T_{\mathrm{pf}} = 0.48\) and 0.52, where \({\dot{\gamma}}_{\mathrm{pl}} > {\dot{\gamma}}_{\mathrm{pf}}\), yielding is ductile; 
while at \(T_{\mathrm{pf}} = 0.45\), where \({\dot{\gamma}}_{\mathrm{pl}} < {\dot{\gamma}}_{\mathrm{pf}}\), yielding is brittle.

To see how deformation distributes in yielding process, 
we calculate the particle nonaffine displacements (Methods) \cite{langer1998pre} accumulated from the beginning of AQS to the emergence of steady continuous deformation for resulting glasses. 
Brittle samples fail as well-annealed glasses do---a shear band through the sample is seen (Fig.~\ref{fig:1}(d)) \cite{berthier2025nrphys}; 
while in ductile samples, no band appears (Fig.~\ref{fig:1}(e)).

\subsection{Heterogeneities in dynamics and response in pre-quench flow}

\begin{figure}[p]
  \centering
  \includegraphics[width=\linewidth,height=.66\textheight,keepaspectratio]{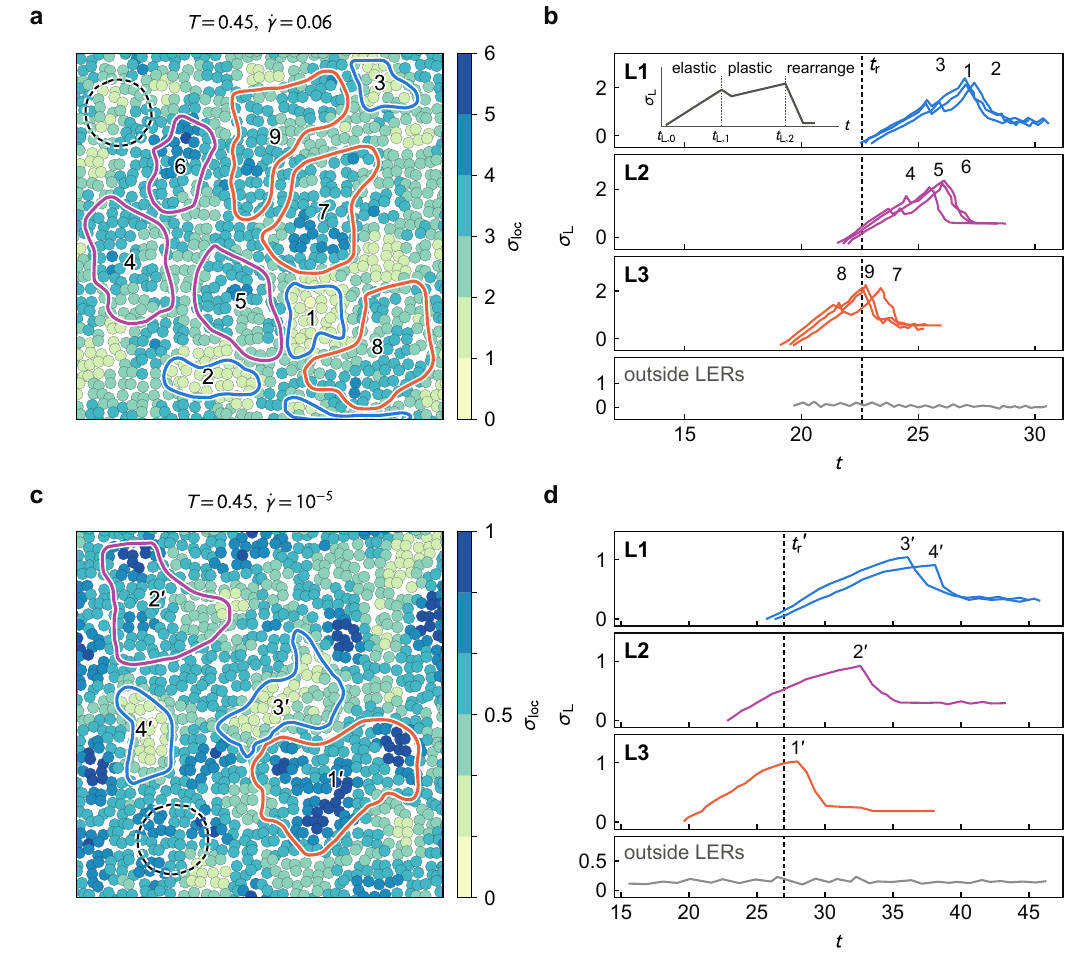}
  \caption{\textbf{Localized elasticity in flow of KA supercooled liquid.} 
           \textbf{a} Snapshot of the KA liquid at \(T = 0.45\) and \(\dot{\gamma} = 0.06\) at a reference time \(t_{\mathrm{r}}\). Nine LERs are identified at this moment. 
           \textbf{b} Stress evolutions \(\sigma_{\mathrm{L}}(t)\) of the nine LERs in \textbf{a}. The vertical dashed line denotes the moment of \(t_{\mathrm{r}}\). 
                      Additionally, the evolution of a region outside all LERs, denoted by a dashed circle in \textbf{a}, is also shown. The inset illustrates the three stages in the life cycle of an LER. 
           \textbf{c} Snapshot of the KA liquid at \(T = 0.45\) and \(\dot{\gamma} = 10^{- 5}\) at a reference time \(t_{\mathrm{r}}'\). Four LERs are identified at this moment. 
           \textbf{d} Stress evolutions \(\sigma_{\mathrm{L}}(t)\) of the four LERs in \textbf{c}. The vertical dashed line denotes the moment of \(t_{\mathrm{r}}'\). 
                      Additionally, the evolution of a region outside all LERs, denoted by a dashed circle in \textbf{c}, is also shown. 
                      In \textbf{a} and \textbf{c}, particles are colored by their atomic-level stresses \(\sigma_{\mathrm{loc}}\). 
                      In \textbf{b} and \textbf{d}, LERs are grouped according to their deformation stages at the reference time.}
  \label{fig:2}
\end{figure}

\bookmark[level=3,dest=\getrefbykeydefault{fig:2}{anchor}{Doc-Start}]{Figure 2}

The results shown in Fig.~\ref{fig:1} suggest that, similar to the thermal history, the pre-quench flow history is also crucial in glass forming process. 
The plausible correlation between the onset of prominent shear thinning and the ductile-to-brittle transition gives a clue for how the flow history matters. 
To understand the dynamics of supercooled liquids, one can refer to the ``solidity'' picture \cite{dyre2006rmp,dyre1999pre,egami2012prl}, 
which suggests that supercooled liquids transiently behave elastically below certain length scales. 
Inspired by this viewpoint, we demonstrate the existence of localized elastic region (LER) in flowing supercooled liquids \cite{wang2022prx,wang2025jcp}. 
An LER contains hundreds of particles that undergo transient affine displacements in flow. 
Such affinity enables the buildup of elastic stress within an LER, followed by plastic yielding and local structural rearrangement. 
Thus, LERs can be viewed as solid-like zones embedded in liquid background. 
Figure~\ref{fig:2}(a) shows a snapshot of a sheared configuration under \(T = 0.45\) and \(\dot{\gamma} = 0.06\) at a given time \(t_{\mathrm{r}}\), 
where \(\dot{\gamma}\) is larger than \({\dot{\gamma}}_{\mathrm{pl}}\). 
Here, nine LERs (LER1 -- LER9) are identified by the convective cluster method proposed in Ref.~\cite{wang2025jcp} (also detailed in SI) and marked by solid lines. 
Figure~\ref{fig:2}(b) shows the evolution of LER's stress \(\sigma_{\mathrm{L}}(t)\) for all LERs marked in Fig.~\ref{fig:2}(a). 
As illustrated in the inset in the first panel of Fig.~\ref{fig:2}(b), during the life cycle of an LER, it sequentially undergoes elastic deformation, plastic yielding, 
and rearrangement that unloads the accumulated stress \cite{wang2025jcp}. 
The beginnings of these three stages are denoted as \(t_{\mathrm{L,0}}\), \(t_{\mathrm{L,1}}\), and \(t_{\mathrm{L,2}}\), respectively. 
Additionally, we circle a region out of any LER in Fig.~\ref{fig:2}(a) (dashed line), and plot its stress evolution in Fig.~\ref{fig:2}(b). 
It behaves like a typical viscous liquid, without any elastic stress accumulation. 
Figure~\ref{fig:2}(c) and (d) give another example, in which the flow is under the condition of \(T = 0.45\) and \(\dot{\gamma} = 10^{- 5}\), 
where \(\dot{\gamma}\) is smaller than \({\dot{\gamma}}_{\mathrm{pl}}\). 
The localized elastic response is also present.

In Fig.~\ref{fig:2}(a) and (c), we color particles by their atomic-level stresses \(\sigma_{\mathrm{loc}}\) \cite{egami2011pmatsci}, whose spatial distribution is heterogeneous and clustered. 
This clustered feature exhibits a general correspondence to the LERs. 
Particularly, LERs at the beginning of elastic deformation correspond to regions with small \(\sigma_{\mathrm{loc}}\), 
while those within plastic yielding stage correspond to regions with large \(\sigma_{\mathrm{loc}}\).

The emergence of the local elastic response in flow can be attributed to the spatially heterogeneous distribution of the intrinsic local mobility \cite{wang2025prr}. 
When the intrinsic local mobility is slower than the external rate, the corresponding local region undergoes elastic deformation driven by the external flow; 
while for the opposing situation, the local region relaxes without being remarkably influenced by external flow---consistent with Maxwell's understanding of viscoelasticity \cite{wang2025prr}. 
As \(\dot{\gamma}\) grows, external shear becomes more and more dominant over the intrinsic local mobility, so that local elastic response becomes increasingly prominent \cite{wang2025prr}. 
In the power-law thinning regime, more than 80\% particles are involved in LERs \cite{wang2025jcp}. 
In this case, LER's behavior governs the nonlinear viscoelasticity of the system \cite{wang2022prx,wang2025jcp}.

\subsection{Glass's residual stress as the heritage of pre-quench flow}

\begin{figure}[p]
  \centering
  \includegraphics[width=\linewidth,height=.66\textheight,keepaspectratio]{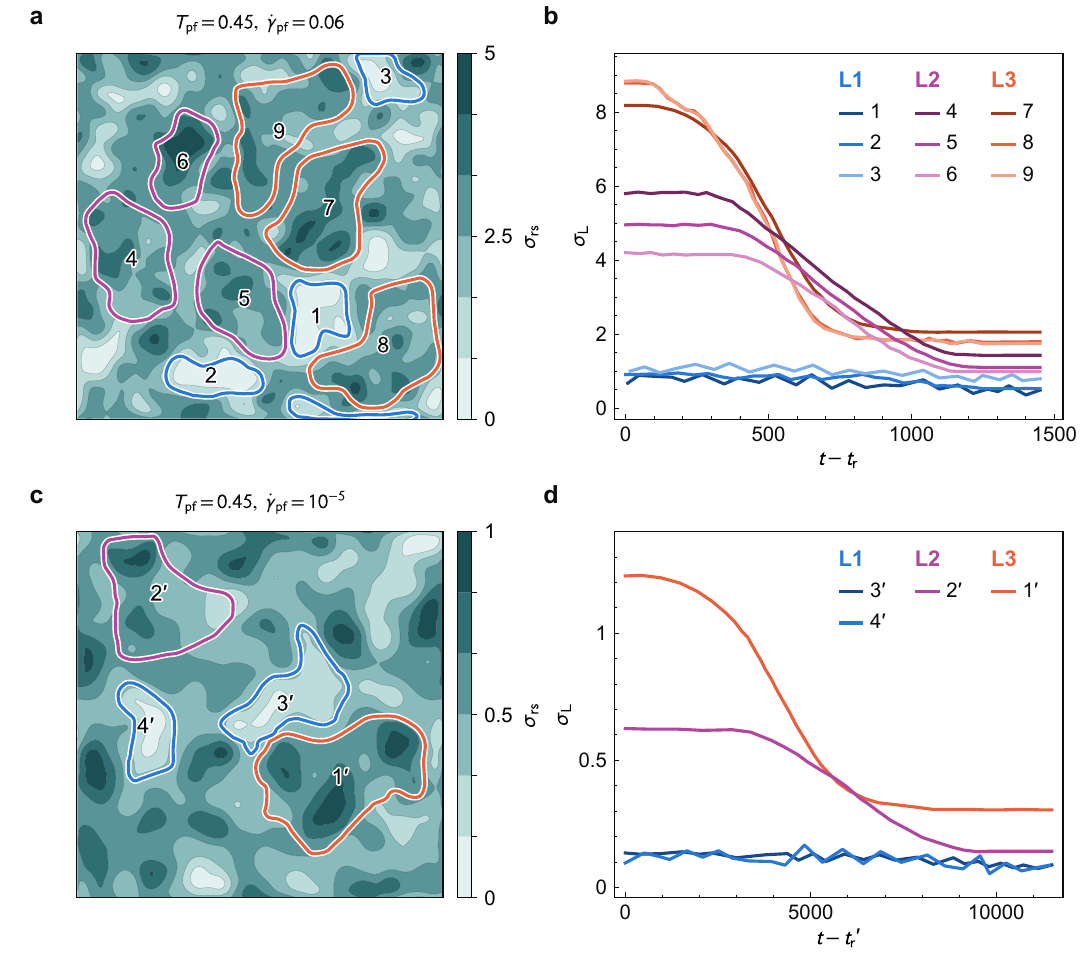}
  \caption{\textbf{Residual stress in resulting glass.} 
           \textbf{a} Distribution of residual stress \(\sigma_{\mathrm{rs}}\) in the glass formed by arresting the flow under \(T_{\mathrm{pf}} = 0.45\) and 
                      \({\dot{\gamma}}_{\mathrm{pf}} = 0.06\) at \(t = t_{\mathrm{r}}\). Regions corresponding to the nine LERs at \(t = t_{\mathrm{r}}\) are marked. 
           \textbf{b} Stress relaxations of the nine regions marked in \textbf{a} since the arrest moment \(t_{\mathrm{r}}\). 
           \textbf{c} Distribution of residual stress \(\sigma_{\mathrm{rs}}\) in the glass formed by arresting the flow under \(T_{\mathrm{pf}} = 0.45\) and 
                      \({\dot{\gamma}}_{\mathrm{pf}} = 10^{- 5}\) at \(t = t_{\mathrm{r}}'\). Regions corresponding to the four LERs at \(t = t_{\mathrm{r}}'\) are marked. 
           \textbf{d} Stress relaxations of the four regions marked in \textbf{c} since the arrest moment \(t_{\mathrm{r}}'\). 
                      In \textbf{a} and \textbf{c}, color denotes the local residual stress \(\sigma_{\mathrm{rs}}\).}
  \label{fig:3}
\end{figure}

With the concept of LER, we scrutinize the process of flow cessation and cooling to see how the flow features are inherited by the resulting glass. 
After cooling to \(T = 0\), the system relaxes to a residual-stress state. 
Figure~\ref{fig:3}(a) shows the distribution of residual stress \(\sigma_{\mathrm{rs}}\) in the glass obtained by stopping and quenching the flow under \(T_{\mathrm{pf}} = 0.45\) 
and \({\dot{\gamma}}_{\mathrm{pf}} = 0.06\) (\({\dot{\gamma}}_{\mathrm{pf}} > {\dot{\gamma}}_{\mathrm{pl}}\)) at \(t = t_{\mathrm{r}}\), and a heterogeneous pattern is seen. 
This feature is closely related to LERs. 
As shown in Fig.~\ref{fig:2}(a) and (b), at the moment of flow cessation \(t = t_{\mathrm{r}}\), nine LERs exist, with each at a different stage of its life cycle. 
To facilitate following discussion, we classify these LERs into three groups according to their deformation stages at \(t = t_{\mathrm{r}}\). 
The first group (denoted as L1) contains LERs that are nearly unstrained, i.e., their \(t_{\mathrm{L,0}}\) values are close to \(t_{\mathrm{r}}\). 
In practice, we identify the LER whose deformation stage at \(t = t_{\mathrm{r}}\) satisfies \(t_{\mathrm{r}} \in \left\lbrack t_{\mathrm{L,0}},t_{\mathrm{L,b}} \right\rbrack\) 
with \(t_{\mathrm{L,b}} = t_{\mathrm{L,0}} + \left( t_{\mathrm{L,1}} - t_{\mathrm{L,0}} \right)/10\) as L1-type. 
LER1 -- LER3 belong to L1. 
The second group (denoted as L2) contains LERs undergoing elastic deformation at \(t = t_{\mathrm{r}}\), i.e., \(t_{\mathrm{r}} \in \left( t_{\mathrm{L,b}},t_{\mathrm{L,1}} \right)\). 
LER4 -- LER6 belong to L2. 
The third group (denoted as L3) contains LERs experiencing plastic yielding at \(t = t_{\mathrm{r}}\), i.e., \(t_{\mathrm{r}} \geq t_{\mathrm{L,1}}\). 
LER7 -- LER9 belong to L3. 
Figure~\ref{fig:3}(b) shows the post-quench stress relaxations (\(t > t_{\mathrm{r}}\)) of the regions corresponding to the nine LERs. 
Interestingly, the relaxation behaviors also exhibit three characteristics, respectively corresponding to the above three groups. 
Regions corresponding to LER7 -- LER9, the most unstable and deformed ones, start stress relaxation right after cooling with most rapid relaxation rates. 
Regions corresponding to LER4 -- LER6 start relaxation later. 
Their relaxations are triggered and facilitated by preceding relaxations, as illustrated in SI. 
Regions corresponding to LER1 -- LER3, which are almost unstrained, barely relax. 
The microscopic configurations of these LERs are well preserved in the residual-stress state. 
In Fig.~\ref{fig:3}(a), we superimpose the positions of LERs at \(t = t_{\mathrm{r}}\) onto the residual stress map. 
It is seen that the residual stress distribution roughly corresponds to the LER distribution. 
Particularly, the regions with smallest residual stresses in the glass well match the LERs belonging to L1 (i.e., LER1 -- LER3) in the pre-quench flow.

\bookmark[level=3,dest=\getrefbykeydefault{fig:3}{anchor}{Doc-Start}]{Figure 3}

The results shown in Fig.~\ref{fig:3}(a) and (b) suggest that the residual stress distribution of the glass inherits the pre-quench flow state at the moment of arrest 
viewed as a patchwork of LERs at different deformation stages. 
This relation has been further tested at many \({\dot{\gamma}}_{\mathrm{pf}}\), 
including both \({\dot{\gamma}}_{\mathrm{pf}} > {\dot{\gamma}}_{\mathrm{pl}}\) and \({\dot{\gamma}}_{\mathrm{pf}} < {\dot{\gamma}}_{\mathrm{pl}}\), for all simulated \(T_{\mathrm{pf}}\). 
Figure~\ref{fig:3}(c) and (d) show another example under \(T_{\mathrm{pf}} = 0.45\) and \({\dot{\gamma}}_{\mathrm{pf}} = 10^{- 5}\), 
where \({\dot{\gamma}}_{\mathrm{pf}}\) is smaller than \({\dot{\gamma}}_{\mathrm{pl}}\). 
The correspondence between the regions with the least residual stress in glass and L1-type LERs is well verified. 
Considering the intimate link between LERs and the residual stress, we name the region in the resulting glass corresponding to a given LER at the moment of arrest as LER's imprint in glass (LIG).

\subsection{Local brittleness, the imprint of LER, governs yielding}

\begin{figure}[p]
  \centering
  \includegraphics[width=\linewidth,height=.66\textheight,keepaspectratio]{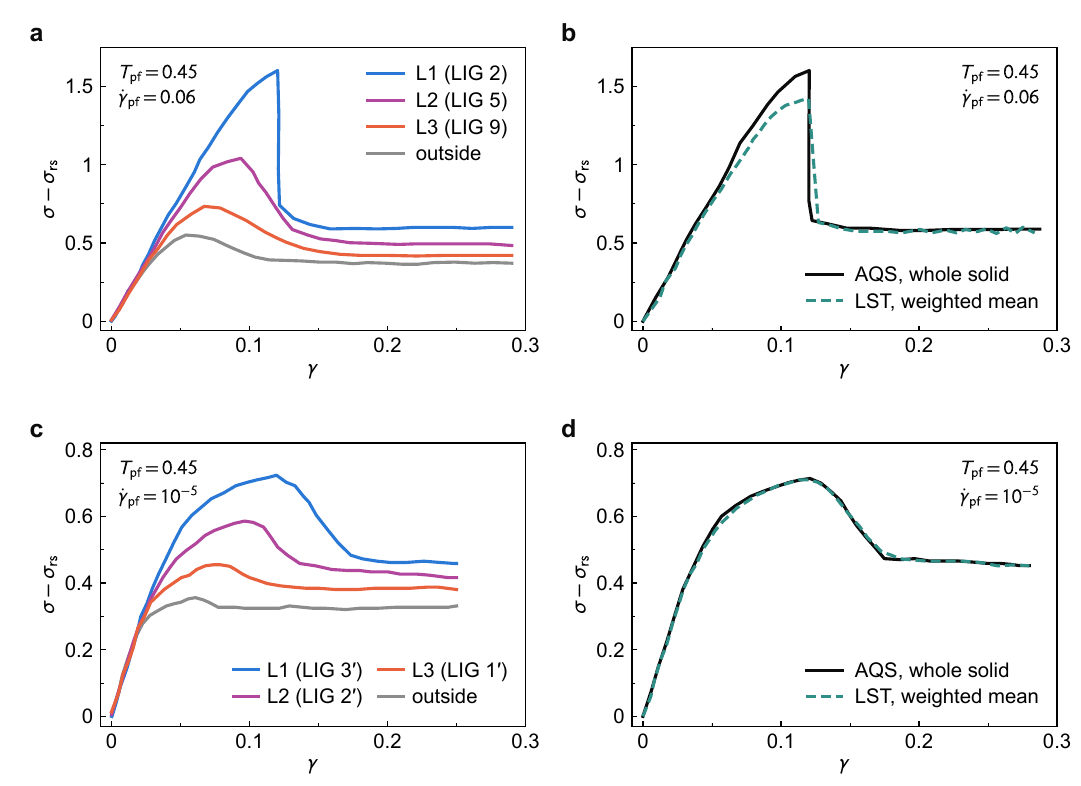}
  \caption{\textbf{Local brittleness determines global yielding. a} 
            Stress-strain results of LST performed to the glass formed by arresting the flow under \(T_{\mathrm{pf}} = 0.45\) and \({\dot{\gamma}}_{\mathrm{pf}} = 0.06\) at \(t = t_{\mathrm{r}}\). 
                      Here, four regions in the glass, respectively the imprints of LER2 (L1-type), LER5 (L2-type), LER9 (L3-type), and a region outside all LERs, are shown. 
           \textbf{b} Comparison between the AQS response of the whole glass and the average of LST curves of all regions in the glass, for the same glass presented in \textbf{a}. 
           \textbf{c} Stress-strain results of LST performed to the glass formed by arresting the flow under \(T_{\mathrm{pf}} = 0.45\) and \({\dot{\gamma}}_{\mathrm{pf}} = 10^{- 5}\) 
                      at \(t = t_{\mathrm{r}}'\). Here, four regions in the glass, respectively the imprints of LER3\textquotesingle{} (L1-type), LER2\textquotesingle{} (L2-type), 
                      LER1\textquotesingle{} (L3-type), and a region outside all LERs, are shown. 
           \textbf{d} Comparison between the AQS response of the whole glass and the average of LST curves of all regions in the glass, for the same glass presented in \textbf{c}.}
  \label{fig:4}
\end{figure}

Above results imply that the mechanical response of glass is related to LERs at the moment of arrest. 
Following this thought, we perform the local shear test (LST, see Methods) \cite{patinet2016prl} to LIGs under \(T_{\mathrm{pf}} = 0.45\) and \({\dot{\gamma}}_{\mathrm{pf}} = 0.06\). 
Figure~\ref{fig:4}(a) displays the LST responses of LIGs corresponding to LER2, LER5, and LER9, respectively belonging to L1, L2, and L3. 
It is seen that the local response in the glass is sharply heterogeneous: 
the LIG corresponding to LER2 exhibits brittle yielding, while other regions, including LIGs from LERs belonging to L2 and L3 and regions outside any LIG, are ductile. 
We average the LST curves of all regions, weighted by the number of particles each contains, and compare the result with the AQS result of the whole glass in Fig.~\ref{fig:4}(b). 
The agreement between these two results suggests that the brittleness of the resulting glass originates from the brittleness of LIGs corresponding to L1-type LERs, 
where the deformation and residual stress are the least. 
We perform same calculations for other cases with \({\dot{\gamma}}_{\mathrm{pf}} > {\dot{\gamma}}_{\mathrm{pl}}\) at \(T_{\mathrm{pf}} = 0.45\), 0.48 and 0.52, where the resulting glasses are brittle. 
It is confirmed that the LIGs corresponding to L1 determine the brittleness of the glasses.

\bookmark[level=3,dest=\getrefbykeydefault{fig:4}{anchor}{Doc-Start}]{Figure 4}

In Fig.~\ref{fig:1}(d), we mark the contours of L1-type LERs at the moment of arrest for the pre-quench condition of \(T_{\mathrm{pf}} = 0.45\) and \({\dot{\gamma}}_{\mathrm{pf}} = 0.06\). 
It is seen that L1-type contours nicely coincide with the shear band. 
We also check other brittle cases, and find that shear band run through at least one contour of L1-type LER at the moment of arrest.
These results suggest that shear banding is not a random localization, it is seeded by the heterogeneous configuration that flow history wrote into the glass. 
Where a shear band forms is still debated. 
Most studies concern glasses prepared by cooling quiescent melts, and they point to soft regions. 
Some argue that the band nucleates at rare soft regions, so that its location is effectively random \cite{ozawa2022prr}, 
whereas others find that it can be predicted from the undeformed structure \cite{falk2022prm}. 
Our glass is instead formed by arresting a flowing melt, and its local regions respond to deformation in distinct ways. 
L1-type LIGs carry the load, yield last and release their stress abruptly, which accounts for most of the stress drop of the whole glass. 
This released stress is redistributed through anisotropic elastic interactions, which couple rearrangements most strongly along the shear direction, 
and it can trigger further rearrangements along this direction \cite{schall2011prl,barrat2018rmp}. 
We suggest that this is why the shear band runs through the regions corresponding to L1-type LERs.

We apply the same analysis to the case of \(T_{\mathrm{pf}} = 0.45\) and \({\dot{\gamma}}_{\mathrm{pf}} = 10^{- 5}\), 
where \({\dot{\gamma}}_{\mathrm{pf}} < {\dot{\gamma}}_{\mathrm{pl}}\) and the resulting glass is ductile. 
In this case, any region in the glass, regardless of which group it corresponds to, exhibits ductile yielding in LST, as illustrated in Fig.~\ref{fig:4}(c). 
The weighted average LST curve again reproduces the AQS response of the whole system, as shown in Fig.~\ref{fig:4}(d). 
With all results shown in Fig.~\ref{fig:4}, we relate glass's yielding behavior to LERs in the pre-quench flow.

\subsection{Fast flow anneals LER, leading to local brittleness}

\begin{figure}[p]
  \centering
  \includegraphics[width=\linewidth,height=.66\textheight,keepaspectratio]{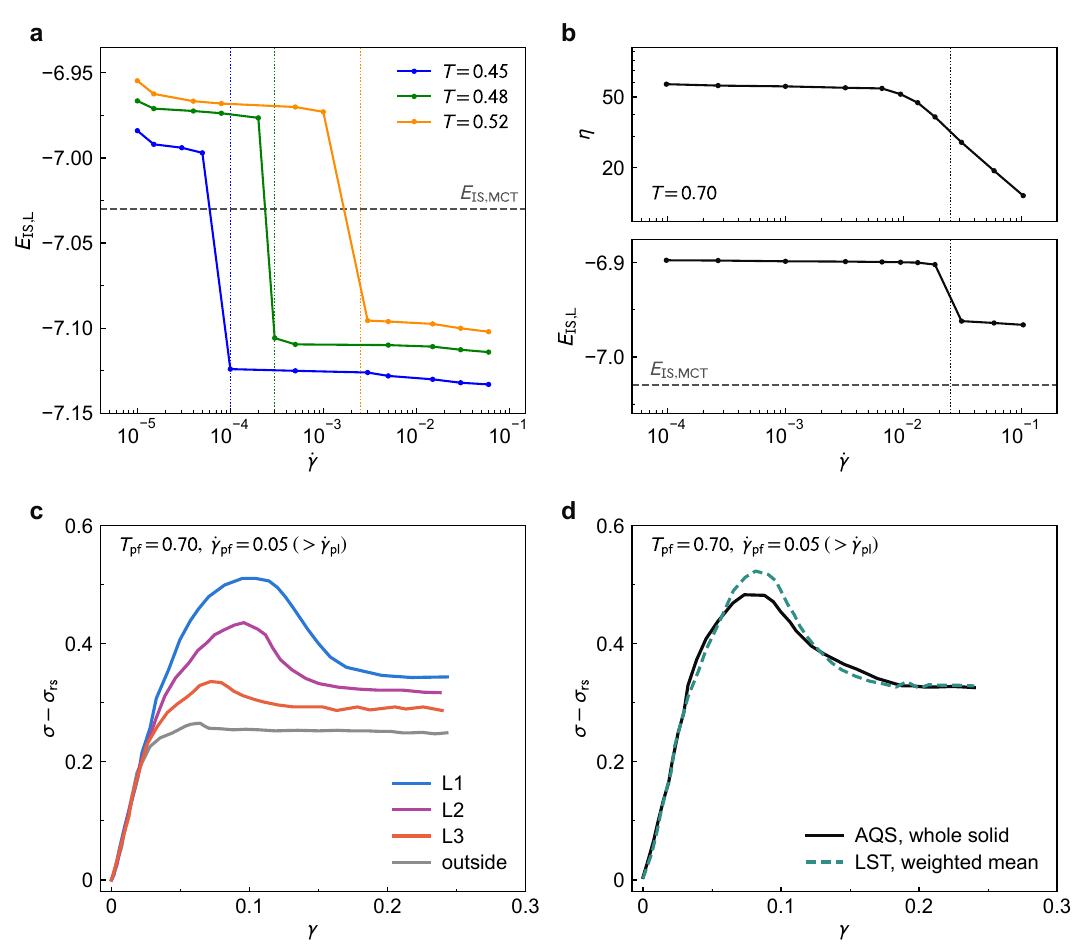}
  \caption{\textbf{Fast flow anneals LERs.} 
           \textbf{a} Mean IS energy per particle of unstrained LERs (\(E_{\mathrm{IS,L}}\)) in flow as a function of \(\dot{\gamma}\) at \(T = 0.45\), 0.48, and 0.52. 
           \textbf{b} \(\eta\left( \dot{\gamma} \right)\) and \(E_{\mathrm{IS,L}}\left( \dot{\gamma} \right)\) in flow at \(T = 0.70\). 
                      In \textbf{a} and \textbf{b}, Vertical dotted lines denote \({\dot{\gamma}}_{\mathrm{pl}}\), and horizontal dashed lines denote \(E_{\mathrm{IS,MCT}}\). 
           \textbf{c} Stress-strain results of LST performed to the glass formed by arresting the flow under \(T_{\mathrm{pf}} = 0.70\) and 
                      \({\dot{\gamma}}_{\mathrm{pf}} = 0.05\) (\({\dot{\gamma}}_{\mathrm{pf}} > {\dot{\gamma}}_{\mathrm{pl}}\)). 
                      Here, four domains in the glass, respectively the imprints of all L1-type LERs, all L2-type LERs, all L3-type LERs, and the total region outside all LERs, are shown. 
           \textbf{d} Comparison between the AQS response of the whole glass and the average of LST curves of all regions in the glass, for the same glass presented in \textbf{c}.}
  \label{fig:5}
\end{figure}

The results shown in Fig.~\ref{fig:4} suggest that the ductile-to-brittle transition of the nearly-unstrained LIGs as \({\dot{\gamma}}_{\mathrm{pf}}\) 
crosses \({\dot{\gamma}}_{\mathrm{pl}}\) is the key to understanding how flow history influences glass yielding. 
In literature, it has been suggested that for glasses formed through quiescent cooling, well-annealed ones are both brittle and low in potential energy, 
while the poorly-annealed ones are ductile with elevated potential energy \cite{ozawa2018pnas}. 
Inspired by this observation, we examine LERs' potential energies through their unstrained inherent structures (IS). 
For a given LER, we first find its starting time of elastic deformation \(t_{\mathrm{L,0}}\). 
Then, for the snapshot of the flow at this moment, we freeze all particles outside this LER, and find its IS by minimizing the potential energy of its configuration using the FIRE algorithm \cite{fire2006prl}. 
For each flow condition, we calculate LER's mean IS energy per particle \(E_{\mathrm{IS,L}}\) by averaging over 30 unstrained LERs. 
The results of \(E_{\mathrm{IS,L}}\left( \dot{\gamma} \right)\) at above three \(T\) are plotted in Fig.~\ref{fig:5}(a). 
Remarkably, \(E_{\mathrm{IS,L}}\) exhibits a jump to lower value at \({\dot{\gamma}}_{\mathrm{pl}}\), where the flow enters the power-law thinning regime. 
This observation, which suggests that shear makes the liquid glassier locally, is in stark contrast to the conventional view that treats shear as a source of effective heating \cite{berthier2002jcp}.

\bookmark[level=3,dest=\getrefbykeydefault{fig:5}{anchor}{Doc-Start}]{Figure 5}

To explore the influence of this jump, we calculate the IS energy per particle \(E_{\mathrm{IS,MCT}}\) for a quiescent system at \(T = T_{\mathrm{MCT}}\), 
and denote the result by a dashed line in Fig.~\ref{fig:5}(a). 
It is seen that as \(\dot{\gamma}\) crosses \({\dot{\gamma}}_{\mathrm{pl}}\) from below, \(E_{\mathrm{IS,L}}\) drops from values higher than \(E_{\mathrm{IS,MCT}}\) 
to values lower than \(E_{\mathrm{IS,MCT}}\). 
Note that the critical role of \(T_{\mathrm{MCT}}\) in the glass formation at quiescent condition has been discussed \cite{sastry2021pnas,berthier2020prl,patinet2020pre}: 
glasses quenched from temperatures below \(T_{\mathrm{MCT}}\) fail abruptly, 
while those quenched from temperatures above \(T_{\mathrm{MCT}}\) yield smoothly (also see SI for a demonstration). 
With above discussion, we suggest that supercooled liquid's flow modulates the yielding of glass by following mechanism: 
Shear rate determines LER's IS energy in flow. 
For rates in the power-law thinning regime, the IS energies of unstrained LERs become lower than \(E_{\mathrm{IS,MCT}}\). 
After flow cessation, the rapid cooling well arrests the IS configurations of nearly-unstrained LERs into the resulting glass. 
These local regions, with local energies lower than \(E_{\mathrm{IS,MCT}}\), yield in a brittle manner, resulting in the brittle yielding of the whole system. 
For rates smaller than \({\dot{\gamma}}_{\mathrm{pl}}\), all regions in flow are with IS energies higher than \(E_{\mathrm{IS,MCT}}\), resulting in a glass that is ductile in part and in whole.

Though the above picture self-consistently explains preceding observations, the combined influence of flow and thermal effect calls for further clarification. 
In Fig.~\ref{fig:5}(b), we show \(\eta\left( \dot{\gamma} \right)\) of the KA system at \(T = 0.70\), higher than all preceding temperatures. 
The result of \(E_{\mathrm{IS,L}}\left( \dot{\gamma} \right)\) is also shown in the same panel. 
Here, both the power-law thinning and a sharp jump of \(E_{\mathrm{IS,L}}\) are seen, again appearing at the same shear rate. 
However, the values of \(E_{\mathrm{IS,L}}\) in the power-law-thinning regime are higher than \(E_{\mathrm{IS,MCT}}\). 
We perform AQS to the glasses obtained by the flow cessation and rapid cooling procedure under \(T_{\mathrm{pf}} = 0.70\) and several \({\dot{\gamma}}_{\mathrm{pf}}\), and LST to local regions. 
The results with \(T_{\mathrm{pf}} = 0.70\) and \({\dot{\gamma}}_{\mathrm{pf}} = 0.05\) are plotted in Fig.~\ref{fig:5}(c). 
Though \({\dot{\gamma}}_{\mathrm{pf}}\) is larger than \({\dot{\gamma}}_{\mathrm{pl}}\), all curves shown here, no matter at local or global level, exhibit ductile behavior. 
Thus, the onset of shear thinning alone cannot determine the yielding of glass. 
A critical IS energy scale, \(E_{\mathrm{IS,MCT}}\), governs the local response, and the flow imprints the brittle mode into glasses by driving its local regions across it from above.

\subsection{Analysis from a coarse-grained model}

\begin{figure}[p]
  \centering
  \includegraphics[width=\linewidth,height=.66\textheight,keepaspectratio]{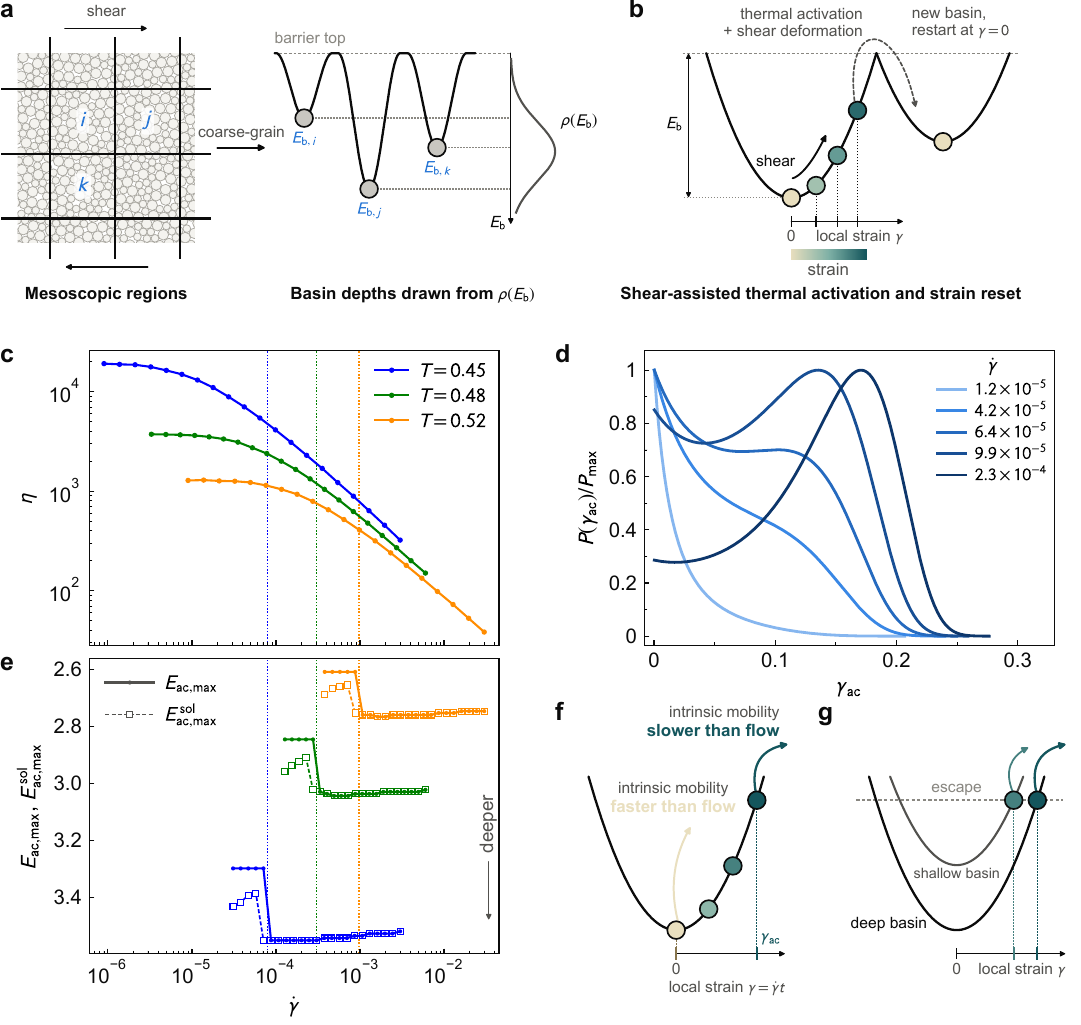}
  \caption{\textbf{Model analysis of flowing supercooled liquids.} 
           \textbf{a} Illustration of the coarse-graining of the model. 
           \textbf{b} Illustration of the shear-facilitated activation from an energy basin. 
           \textbf{c} Model results of the steady-shear viscosity \(\eta\) as a function of shear rate \(\dot{\gamma}\) at \(T = 0.45\), 0.48, and 0.52. 
           \textbf{d} Distributions of local activation strain \(\gamma_{\mathrm{ac}}\) (\(P\left( \gamma_{\mathrm{ac}} \right)\)), normalized by maximal values \(P_{\mathrm{max}}\), 
                      at \(T = 0.45\) and different \(\dot{\gamma}\). 
           \textbf{e} \(\dot{\gamma}\)-dependences of the most probable basin depth \(E_{\mathrm{ac,max}}\) and 
                      the most probable basin depth of solid-like blocks \(E_{\mathrm{ac,max}}^{\mathrm{sol}}\) at \(T = 0.45\), 0.48, and 0.52. 
                      Vertical dotted lines in \textbf{c} and \textbf{e} denote \({\dot{\gamma}}_{\mathrm{pl}}\). 
           \textbf{f} The comparison between intrinsic local mobility and external flow governs \(\gamma_{\mathrm{ac}}\). 
           \textbf{g} Illustration of the strong positive correlation between local activation strain \(\gamma_{\mathrm{ac}}\) and basin depth.}
  \label{fig:6}
\end{figure}

In our picture, the root of the flow effect, and probably also the most unexpected observation, 
is the jump of local potential energy in flow induced by increasing \(\dot{\gamma}\) into the power-law-thinning regime. 
To clarify its physical origin, we perform an analysis with a coarse-grained, mean-field-like model, 
which has been applied to understand the nonlinear viscoelasticity of supercooled liquids in our previous work \cite{wang2025prr}. 
Inspired by the soft glassy rheology (SGR) model \cite{cates1997prl}, this model conceptually divides the system into mesoscopic coherent blocks, each trapped within a local energy basin. 
The basin depth \(E_{\mathrm{b}}\) follows a distribution \(\rho\left( E_{\mathrm{b}} \right)\), which can be obtained from the equilibrium dynamics of the system. 
Figure~\ref{fig:6}(a) gives a sketch of the model. 
When external shear is applied, a block accumulates a local strain \(\gamma_{\mathrm{b}}\sim\dot{\gamma}t\) 
and an elastic energy \(E_{\mathrm{el}}\left( \gamma_{\mathrm{b}} \right)\sim\gamma_{\mathrm{b}}^{2}\) that lowers its energy barrier to 
\(E_{\mathrm{b}} - E_{\mathrm{el}}\left( \gamma_{\mathrm{b}} \right)\). 
A block escapes from its basin by thermal activation with a rate of \(\sim \mathrm{e}^{- \left\lbrack E_{\mathrm{b}} - E_{\mathrm{el}}\left( \gamma_{\mathrm{b}} \right) \right\rbrack/T}\), 
and then enters a new basin with zero strain and a new depth sampled from \(\rho\left( E_{\mathrm{b}} \right)\) (Fig.~\ref{fig:6}(b)). 
With these thoughts, an SGR-like equation can be written for the joint distribution \(P\left( \gamma_{\mathrm{b}},E_{\mathrm{b}};t \right)\) of local strain \(\gamma_{\mathrm{b}}\) 
and local basin depth \(E_{\mathrm{b}}\). 
The details of this model and following analysis are given in SI. 
Figure~\ref{fig:6}(c) shows the model results of shear thinning at \(T = 0.45\), 0.48, and 0.52. 
The model reproduces the MD results at a semi-quantitative level. 
Particularly, the model \({\dot{\gamma}}_{\mathrm{pl}}\) shifts to lower values as \(T\) decreases. 
This shift arises from the \(T\)-dependence of \(\rho\left( E_{\mathrm{b}} \right)\)---upon cooling, a supercooled liquid explores deeper basins in its potential energy landscape, 
resulting in the shift of \(\rho\left( E_{\mathrm{b}} \right)\) to larger values of \(E_{\mathrm{b}}\).

\bookmark[level=3,dest=\getrefbykeydefault{fig:6}{anchor}{Doc-Start}]{Figure 6}

In this model, the mesoscopic viscoelasticity is reflected by the local activation strain \(\gamma_{\mathrm{ac}}\). 
For a block, \(\gamma_{\mathrm{ac}}\) is the strain at which it escapes from its basin. 
Figure~\ref{fig:6}(d) shows the distribution of \(\gamma_{\mathrm{ac}}\) (\(P\left( \gamma_{\mathrm{ac}} \right)\)) at different \(\dot{\gamma}\) and \(T = 0.45\). 
Generally, \(P\left( \gamma_{\mathrm{ac}} \right)\) exhibits a bimodal feature, with one peak at \(\gamma_{\mathrm{ac}} \approx 0\) and another peak at a finite strain. 
The first peak represents the liquid-like, Newtonian response. 
For this case, the local intrinsic mobility, represented by \(\sim \mathrm{e}^{- E_{\mathrm{b}}/T}\), is fast compared with the flow rate, so that the block is activated thermally, 
without being significantly strained by external flow. 
In contrast, the second peak represents the solid-like response. 
Here, the local intrinsic mobility is slower than the flow rate. 
Consequently, the block can be appreciably strained by external flow and exhibits non-negligible elastic deformation before being activated. 
Figure~\ref{fig:6}(f) summarizes these two situations. 
As \(\dot{\gamma}\) increases, external flow becomes more and more dominant over the local intrinsic mobility, manifested by the enhancement of the second peak. 
Notably, as \(\dot{\gamma}\) crosses \({\dot{\gamma}}_{\mathrm{pl}}\) from below, the second peak becomes prevailing over the first peak.

\(\gamma_{\mathrm{ac}}\) has a strong correlation with the basin depth: the deeper the basin, the more difficult it is for the block to be activated, 
and thus, the larger the strain achievable therein (see Fig.~\ref{fig:6}(g) for an illustration). 
As \(\dot{\gamma}\) crosses \({\dot{\gamma}}_{\mathrm{pl}}\), the most probable \(\gamma_{\mathrm{ac}}\) jumps from about zero to a finite value, 
corresponding to a jump in the most probable basin depth. 
To verify this thought, we calculate the joint distribution of \(\gamma_{\mathrm{ac}}\) and \(E_{\mathrm{ac}}\) (\(f\left( \gamma_{\mathrm{ac}},E_{\mathrm{ac}} \right)\)), 
where \(E_{\mathrm{ac}}\) is the depth of the basin that traps the block before the activation strain \(\gamma_{\mathrm{ac}}\) is reached. 
We then calculate the most probable \(\gamma_{\mathrm{ac}}\) and \(E_{\mathrm{ac}}\), denoted as \(\gamma_{\mathrm{ac,max}}\) and \(E_{\mathrm{ac,max}}\), 
which locate the maximum of \(f\left( \gamma_{\mathrm{ac}},E_{\mathrm{ac}} \right)\). 
The results of \(E_{\mathrm{ac,max}}\left( \dot{\gamma} \right)\) are shown in Fig.~\ref{fig:6}(e). 
It is seen that \(E_{\mathrm{ac,max}}\), representing the major channel through which most blocks relax, 
exhibits a jump to deeper values as \(\dot{\gamma}\) crosses \({\dot{\gamma}}_{\mathrm{pl}}\). 
This result suggests that the flow becomes more solid-like in local response upon entering the shear-thinning regime.

As discussed above, this model can distinguish between liquid-like and solid-like responses for local regions based on the bimodal feature of \(\gamma_{\mathrm{ac}}\). 
Therefore, we can further calculate the most probable basin depth of the solid-like blocks \(E_{\mathrm{ac,max}}^{\mathrm{sol}}\). 
The results of \(E_{\mathrm{ac,max}}^{\mathrm{sol}}\) as a function of \(\dot{\gamma}\) are given in Fig.~\ref{fig:6}(e) too. 
Interestingly, \(E_{\mathrm{ac,max}}^{\mathrm{sol}}\) also exhibits a jump at \(\dot{\gamma} \approx {\dot{\gamma}}_{\mathrm{pl}}\). 
This observation is conceptually consistent with the MD results in Fig.~\ref{fig:5}(a), where the jump of LER's potential energy at \(\dot{\gamma} \approx {\dot{\gamma}}_{\mathrm{pl}}\) is shown. 
Our model analysis suggests that shear can ``anneal'' the flowing liquid locally by driving the solid-like regions toward deeper energy basins. 
Such deeper basins are otherwise reached by cooling or, in the athermal limit, by straining local regions deterministically out of shallower ones \cite{sastry2021prl,wyart2014pnas,lacks2004prl,lequeux2002prl}.

\section{Conclusions}

In summary, we reveal how the flow of supercooled liquids modulates the yielding mode of final glass products. 
Within an appropriate processing temperature range, 
the yielding of the final glass exhibits a transition from ductile to brittle as the pre-quench flow of the supercooled liquid enters the pronounced shear-thinning regime. 
The microscopic mechanism originates from the dynamic heterogeneity in supercooled liquids. 
When the flow reaches the shear-thinning regime, slow regions, i.e., regions that are dynamically slower than the external shear and respond in a solid-like manner, 
are annealed into deeper potential-energy basins. 
After flow cessation and quenching, the imprints of the nearly-unstrained, annealed regions in the final glass yield brittlely, 
as though they were quenched from a temperature lower than the processing temperature. 
This local brittleness in turn results in the global brittle yielding. 
It's worth noting that a threshold \(E_{\mathrm{IS,MCT}}\), given by the IS energy of the quiescent liquid at \(T_{\mathrm{MCT}}\), is of critical importance. 
The local brittleness emerges only when the local basins fall below this threshold.

Beyond the KA system, we also investigate a model glass-forming alloy, \(\mathrm{Cu}_{50}\mathrm{Zr}_{50}\) \cite{wang2012pmatsci,evanma2022pnas}. 
Different from the extremely rapid quenching rate used in the KA system, this model allows the use of a swap algorithm \cite{vcsgc2012prb}, 
which gives access to quenching rates comparable to laboratorial practice \cite{johnson2011science}. 
The results, detailed in SI, confirm our picture in this metallic system with finite quenching rates. 
Our results provide an instructive basis for rationally tuning the yielding of glass products through precisely controlling the pre-quench flow.

\clearpage

\section{Methods}

\subsection{Molecular dynamics simulations of the KA system}

The Kob--Andersen (KA) system adopted here is a binary mixture of \(N = 23328\) particles of two types, 18662 big (\(\mathrm{b}\)) and 4666 small (\(\mathrm{s}\)), 
in a cubic box with periodic boundary conditions at number density \(1.2\). 
Particles interact through the Lennard-Jones (LJ) potential

\begin{equation}
  \label{eq:lj-potential}
  U_{\alpha\beta}\left( r_{ij} \right) = 4\varepsilon_{\alpha\beta}\left\lbrack \left( \frac{\sigma_{\alpha\beta}}{r_{ij}} \right)^{12} - \left( \frac{\sigma_{\alpha\beta}}{r_{ij}} \right)^{6} \right\rbrack
\end{equation}
where \(\alpha\) and \(\beta\) denote the types of particles \(i\) and \(j\), and \(r_{ij}\) is their separation distance. 
Both particle types have the same mass \(m\). 
We use reduced LJ units, taking \(\varepsilon_{\mathrm{bb}}\) as the unit of energy, \(\sigma_{\mathrm{bb}}\) as the unit of length, 
\(\sqrt{m\sigma_{\mathrm{bb}}^{2}\text{/}\varepsilon_{\mathrm{bb}}}\) as the unit of time, and \(\varepsilon_{\mathrm{bb}}\text{/}k_{\mathrm{B}}\) as the unit of temperature, 
where \(k_{\mathrm{B}}\) is the Boltzmann constant. 
Stresses are reported in unit of \(\varepsilon_{\mathrm{bb}}/\sigma_{\mathrm{bb}}^{3}\). 
The interaction parameters are \(\varepsilon_{\mathrm{bb}} = 1.0\), \(\varepsilon_{\mathrm{bs}} = 1.5\), \(\varepsilon_{\mathrm{ss}} = 0.5\), 
\(\sigma_{\mathrm{bb}} = 1.0\), \(\sigma_{\mathrm{bs}} = 0.8\), and \(\sigma_{\mathrm{ss}} = 0.88\). 
The potential is cut off at \(r_{\mathrm{c}} = 2.5\,\sigma_{\alpha\beta}\) and shifted so that \(U\left( r_{\mathrm{c}} \right) = 0\). 
The equations of motion are integrated with a time step of \(0.005\) in the \emph{NVT} ensemble (constant particle number, volume, and temperature) using a Nosé--Hoover thermostat. 
Configurations are first equilibrated at a high temperature (\(T = 2.0\)) and then cooled to the target temperature in the supercooled regime at a rate of \(10^{- 3}\). 
At that temperature, the system is equilibrated for \(30\tau_{\upalpha}\) before shear is applied, where \(\tau_{\upalpha}\) is the structural relaxation time.

Shear flow is imposed through the SLLOD equations of motion together with Lees--Edwards boundary conditions \cite{allen2017book}. 
As in the quiescent simulations, we use the \emph{NVT} ensemble with a Nosé--Hoover thermostat, which here acts on the velocities relative to the linear flow profile. 
The flow rate is set by the shear rate \(\dot{\gamma}\); the flow is along \(x\) and the velocity gradient along \(y\). 
During shear, we monitor the shear stress \(\sigma_{\mathrm{xy}}\) as a function of time, computed from the interparticle forces through the virial expression

\begin{equation}
  \label{eq:virial-stress}
  \sigma_{\mathrm{xy}}(t) = - \frac{1}{V}\sum_{i < j}^{}\frac{x_{ij}\, y_{ij}}{r_{ij}}\, f_{ij}
\end{equation}
where \(V\) is the box volume, \(f_{ij}\) is the central force that particle \(j\) exerts on particle \(i\), and \(x_{ij}\) and \(y_{ij}\) are the \(x\) and \(y\) components of their separation. 
The kinetic contribution is neglected because it is small compared with the virial term. 
The viscosity is then \(\eta = \left\langle \sigma_{\mathrm{xy}}(t) \right\rangle_{\mathrm{ss}}\text{/}\dot{\gamma}\), 
where \(\left\langle \cdot \right\rangle_{\mathrm{ss}}\) denotes the time average over the steady state. 
All simulations are performed with LAMMPS \cite{lammps}.

To mimic the ``flow--arrest'' process in glass fabrication, we stop the steady shear at a given time and immediately quench the system. 
At flow cessation, the equations of motion switch from SLLOD back to the \emph{NVT} equations used in the quiescent simulations, and the box shape is kept fixed during cooling. 
The system is then cooled to \(T = 0\) at a rate of \(10^{- 5}\) in LJ units with the \emph{NVT} integrator of LAMMPS. 
A cooling rate of \(10^{- 5}\) in LJ units corresponds to roughly \(10^{11}\text{--}10^{12}\,\mathrm{K/s}\) in physical units. 
For this conversion, we estimate the LJ parameters of a metallic system, taking copper as a reference \cite{cuparam}: 
\(\varepsilon_{\mathrm{bb}} \sim 0.41\,\mathrm{eV}\) (that is, \(\varepsilon_{\mathrm{bb}}\text{/}k_{\mathrm{B}} \sim 4753\,\mathrm{K}\)), 
\(\sigma_{\mathrm{bb}} \sim 2.34\, \text{\AA}\), and \(\sqrt{m\sigma_{\mathrm{bb}}^{2}\text{/}\varepsilon_{\mathrm{bb}}} \sim 0.3\,\mathrm{ps}\). 
These are order-of-magnitude estimates, and their precise values do not affect the conclusions. 
The cooling rates in the two unit systems are related by

\begin{equation}
  \label{eq:cooling-rate}
  {\dot{T}}_{\mathrm{metal}} = \frac{\varepsilon_{\mathrm{bb}}\text{/}k_{\mathrm{B}}}{\sqrt{m\sigma_{\mathrm{bb}}^{2}\text{/}\varepsilon_{\mathrm{bb}}}}\,{\dot{T}}_{\mathrm{LJ}}
\end{equation}
where \({\dot{T}}_{\mathrm{metal}}\) and \({\dot{T}}_{\mathrm{LJ}}\) are the cooling rates in physical and LJ units, respectively. 
With this conversion, a cooling rate of \(10^{12}\,\mathrm{K/s}\) corresponds to about \(6 \times 10^{- 5}\) in LJ units, of the same order as our quench rate. 
Our quench is therefore much faster than that in conventional glass forming (at most about \(10^{4}\,\mathrm{K/s}\)) \cite{johnson2011science}.

\subsection{Athermal quasistatic shear (AQS)}

We probe the mechanical response of the resulting glasses with the AQS protocol \cite{maloney2006pre}. 
The glass is first brought to its inherent structure by energy minimization with the FIRE algorithm \cite{fire2006prl}. 
Simple shear is then applied stepwise at constant volume, along the pre-quench flow direction. 
In each step, a small strain increment \(\Delta\gamma = 10^{- 4}\) is applied as an affine deformation of the box and of all particle positions (with Lees--Edwards boundary conditions). 
The configuration is then relaxed to its local energy minimum with FIRE. 
The minimization stops when the relative change in potential energy between consecutive iterations falls below \(10^{- 6}\). 
We checked that using a stricter convergence criterion had little effect on the results. 
The two steps are repeated until the accumulated strain reaches \(\gamma = 0.3\). 
No thermostat is applied during AQS. 
After each minimization, the shear stress \(\sigma_{\mathrm{xy}}\) is computed by the virial expression above.

\subsection{Nonaffine displacement}

For a resulting glass, we compute the particle-wise local nonaffine displacement \(D^{2}\) \cite{langer1998pre} accumulated from the beginning of AQS, denoted as \(t_{\mathrm{AQS,0}}\), 
until the emergence of the steady plateau of the AQS stress after yielding, denoted as \(t_{\mathrm{AQS,s}}\). 
For particle \(i\), its first-neighbor shell is identified in the undeformed glass, with the first minimum of the pair correlation function \(g(r)\) as the cutoff. 
The separation vector between a nearest-neighboring particle \(j\) and the reference particle \(i\) at the moment \(t\) is denoted by 
\(\boldsymbol{r}_{ij}(t) = \boldsymbol{r}_{j}(t) - \boldsymbol{r}_{i}(t)\). 
Then, the local nonaffine displacement for particle \(i\) is given by:

\begin{equation}
  \label{eq:nonaffine-displacement}
  D_{i}^{2} = \min_{\boldsymbol{T}}{\frac{1}{N_{\mathrm{n},i}}\sum_{j = 1}^{N_{\mathrm{n},i}}\left| \boldsymbol{r}_{ij}\left( t_{\mathrm{AQS,s}} \right) - \boldsymbol{T} \cdot \boldsymbol{r}_{ij}\left( t_{\mathrm{AQS,0}} \right) \right|^{2}}
\end{equation}
where \(N_{\mathrm{n},i}\) is the number of nearest neighbors of particle \(i\), and \(\boldsymbol{T}\) represents an affine transformation tensor. 
By adjusting \(\boldsymbol{T}\), one can minimize the residual nonaffine displacement, giving the local nonaffine displacement for particle \(i\).

\subsection{Local shear test (LST)}

To probe the mechanical response of individual LIGs, we use a modified local shear test (LST) \cite{patinet2016prl}. 
All particles outside the region of interest are constrained to follow only the affine deformation and are excluded from the energy minimization, 
whereas the particles inside the region of interest relax freely. 
The system is sheared with the AQS protocol described above. 
Stress changes associated with nonaffine relaxation therefore arise from the selected region. 
Unlike the standard LST, which probes spherical regions, we probe the regions bounded by the LIG contours (see main text).

\bibliographystyle{naturemag-consistent}
\bibliography{refs}

\section{Acknowledgements}

This research was partially supported by National Natural Science Foundation of China (no.~12675395).
Computational resources were provided by the Center of High Performance Computing, Tsinghua University.

\end{document}